\documentclass[11pt, a4paper, reqno]{amsart}

\usepackage{anysize}
\usepackage[utf8]{inputenc}
\usepackage{amsmath}
\usepackage{mathtools}
\usepackage{amssymb}
\usepackage{hyperref}
\usepackage{thmtools, thm-restate}
\usepackage{xcolor}
\usepackage{mdframed}
\usepackage{enumerate}
\usepackage{complexity}
\usepackage{mathrsfs}

\usepackage{comment}

\usepackage{quantikz}
\usepackage{tikz}
\usetikzlibrary{arrows,positioning,shapes.geometric}

\marginsize{2.5cm}{2.5cm}{3cm}{3cm}

\newtheorem{corollary}{Corollary}
\newtheorem{lemma}{Lemma}
\newtheorem{proposition}{Proposition}

\theoremstyle{definition}
\newtheorem{definition}{Definition}

\newcommand{\CC}{\mathbb{C}}      		    	
\newcommand{\QQ}{\mathbb{Q}}      		    	
\newcommand{\NN}{\mathbb{N}}		            	
\newcommand{\ZZ}{\mathbb{Z}}			        	
\newcommand{\eps}{\varepsilon}
\newcommand{\U}{\mathbf{U}}				

\newcommand{\SampQNC}{\mathsf{SampQNC}}	
\newcommand{\SampBQP}{\mathsf{SampBQP}}	
\renewcommand{\poly}{\mathrm{poly}}
\renewcommand{\polylog}{\mathrm{polylog}}
\newcommand{\size}{\mathrm{size}}
\newcommand{\depth}{\mathrm{depth}}

\renewcommand{\D}{\mathcal{D}}
\renewcommand{\S}{\mathcal{S}}
\newcommand{\Bernoulli}{\mathrm{Bernoulli}}

\renewcommand{\P}{\mathcal{P}}				
\newcommand{\Q}{\mathcal{Q}}				
\newcommand{\SampC}{\mathsf{SampC}}

\renewcommand{\ket}[1]{| #1 \rangle}				
\renewcommand{\bra}[1]{\langle #1 |}				
\renewcommand{\G}{\mathrm{G}}				
\renewcommand{\D}{\mathcal{D}}				
\newcommand{\Toffoli}{\mathrm{Toffoli}}

\newcommand{\defeq}{\coloneqq}              			
\newcommand{\eref}[1]{Eq.~(\ref{#1})}           		
\newcommand{\sref}[1]{Section~\ref{#1}}    		
\newcommand{\thmref}[1]{Theorem~\ref{#1}}   		
\newcommand{\lemref}[1]{Lemma~\ref{#1}}     		
\newcommand{\propref}[1]{Proposition~\ref{#1}}     	

\begin{document}

\title[Low Depth Quantum Circuits are Gate Set Dependent]{Low Depth Quantum Circuits are Gate Set Dependent}

\author[Matthew Fox]{Matthew Fox}
\address{Department of Physics, University of Colorado Boulder}
\email{matthew.fox@colorado.edu}

\author[Chaitanya Karamchedu]{Chaitanya Karamchedu$^\dagger$}
\address{Department of Computer Science, University of Maryland, College Park}
\email{cdkaram@umd.edu}

\thanks{$^\dagger$ The authors contributed equally.}

\begin{abstract}
We prove that the set of distributions from which uniform, polynomial-size, and depth $d$ quantum circuits can sample within constant total variation distance is a function of the underlying $r$-qubit gate set whenever $dr^d = o(\log n)$. We use this result to show that for all universal gate sets $\G_1$ with algebraic entries (e.g., the Clifford + $T$ or $\Toffoli$ + $H$ gate sets), there exists a non-universal gate set $\G_2$, also with algebraic entries, such that constant-depth circuits over $\G_2$ can exactly sample from a distribution from which $\log\log n$-depth circuits over $\G_1$ cannot even approximately sample. In consequence, no quantum compilation algorithm can surpass a $\log\log n$-depth barrier, and established sampling advantages of shallow quantum circuits over shallow classical circuits do not necessarily hold relative to all universal gate sets.
\end{abstract}

\maketitle

\section{Introduction}
\label{sec:introduction}

Low-depth quantum circuits provide a playground for understanding quantum computational advantages. For example, in their landmark 2018 paper, Bravyi, Gosset, and K{\"o}nig proved unconditionally that there is a relational (i.e., search) problem, which maps particular inputs to particular outputs, that a shallow (i.e., constant-depth) quantum circuit can solve that no shallow, bounded fan-in, classical circuit can solve \cite{BGK18}. Later, Bene Watts and Parham extended this result to an unconditional input-independent \emph{sampling} separation between shallow quantum and classical circuits, under an appropriate restriction on the classical circuit's random inputs \cite{BWP23}. Shortly after, Grier et al.~improved this sampling advantage by constructing a family of distributions from which geometrically-local and shallow quantum circuits can \emph{exactly} sample, but from which no shallow classical circuit with bounded fan-in can even approximately sample, even when afforded arbitrary product-distributed random inputs \cite{GKMOW26}. Several other results exist along these and other lines, including \cite{TD04, FGHZ05, LeG19, WKST19}.

From an experimental point of view, these low-depth quantum advantage results make the task of demonstrating a quantum advantage distinct from realizing a universal fault-tolerant quantum computer. Indeed, whereas universal fault-tolerant quantum computation requires the ability to implement arbitrarily long quantum computations while suppressing errors through quantum error correction, shallow quantum circuits have a depth independent of the system size. Consequently, implementing a shallow quantum circuit does not require a scalable fault-tolerant architecture, nor does it require maintaining quantum coherence over a number of sequential computational steps that grows with the input size. This makes shallow circuit quantum advantage a particularly appealing target for near-term quantum devices. Indeed, previous work has established that certain shallow circuit advantages persist even in the presence of noise \cite{BGKT20}, further supporting the experimental relevance of this approach \cite{Pre18}.

However, from a theoretical perspective, these low-depth quantum advantage results seem to be in tension with the Solovay--Kitaev theorem, which establishes that any finite universal gate set can efficiently approximate arbitrary single-qubit unitaries using gates from that set \cite{NC11}. Specifically, one might expect the Solovay--Kitaev theorem to imply that low-depth quantum circuits over different universal gate sets should be computationally equivalent. However, this intuition overlooks an important distinction between efficient gate synthesis and low-depth circuit simulation: the Solovay--Kitaev theorem and its extensions (e.g., \cite{BG21}) only guarantee a \emph{polylogarithmic} depth overhead in its simulation, rather than a constant depth overhead. In fact, this is no accident, as a simple counting argument proves that any Solovay--Kitaev-like algorithm for approximating arbitrary single-qubit unitaries to inverse-polynomial precision necessarily incurs $\log n$-depth in the worst case \cite{HRC02}, and more general synthesis algorithms that use ancillae require $\Omega(\log \log (n))$-depth \cite{KSV02, Vas26}. Nevertheless, gate-by-gate synthesis is only a sufficient condition for \emph{computational} compilation: two circuits may produce approximately the same output distribution without approximately synthesizing the same individual gates. This raises the question whether low-depth quantum circuits can be computationally compiled across different universal gate sets with, say, constant-depth overhead.

In this paper, we show that the answer is no and that one requires at least $\log \log n$ depth for any such computational compilation task, which extends the recent result of Vasconcelos \cite{Vas26}. Specifically, we show that for all $r$-qubit \emph{universal} gate sets $\G_1$ (e.g., the $2$- and $3$-qubit gate sets $\{H, T, \mathrm{CNOT}\}$ and $\{H, \Toffoli\}$, respectively), one can always find a \emph{non-universal} gate set $\G_2$ such that \emph{constant}-depth circuits over $\G_2$ can \emph{exactly} sample from a distribution from which depth-$d$ circuits over $\G_1$ cannot even approximately sample, provided that $dr^d = o(\log n)$. More precisely, with $\SampQNC^d_\eps(\G)$ equal to the set of distributions from which uniform, polynomial-size, and depth-$d$ circuits over the gate set $\G$ can sample within total variation distance $\eps$,\footnote{In this paper, $\NC^d$ means depth at most $d(n)$, whereas traditionally $\NC^d$ means depth $O(\log^d n)$.} we prove the following result.

\begin{restatable}{theorem}{mainthmone}
\label{thm:main1}
For all $r$-qubit, algebraic, and universal gate sets $\G_1$, there exists an algebraic and non-universal gate set $\G_2$ such that for all $\eps < 1$ and all depth functions $d : \NN \rightarrow \NN$ for which $dr^d = o(\log n)$, $\SampQNC^{O(1)}_0(\G_2) \not\subseteq \SampQNC^d_\eps(\G_1)$.
\end{restatable}

Note that the non-universality assumption on $\G_2$ is incidental as one can always make $\G_2$ universal by appending, say, $\{H, T, \mathrm{CNOT}\}$ to it. Now, since $d = O(1)$ satisfies $dr^d = o(\log n)$ for all $r \geq 1$, \thmref{thm:main1} implies that shallow quantum circuits are necessarily gate set dependent. Hence, any purported unconditional advantage of shallow quantum circuits over shallow classical circuits may, in fact, depend on the gate set used in the proof of the quantum advantage result. Specifically, if X denotes any computational model like shallow classical circuits, then any result of the form ``shallow quantum circuits over a universal gate set $\G$ can perform a task that no X can perform'' is potentially contingent on the specific choice of gate set $\G$ used, and therefore does not necessarily hold for all universal gate sets $\G$. Moreover, since $d = a \log \log n$ satisfies $dr^d = o(\log n)$ whenever $a \log r < 1$,\footnote{To see this, note that under the stated assumptions,
$$
dr^d = a\log \log n \cdot r^{a \log \log n} = a \log \log n \cdot (\log n)^{a \log r},
$$
where the second equality follows from the logarithm rule $x^{\log y} = y^{\log x}$ whenever $x, y > 1$. Evidently, this expression is $o(\log n)$ if and only if $a \log r < 1$.} \thmref{thm:main1} also implies that there is a fundamental $\log\log n$-depth barrier for computational compilation, as claimed.

Ultimately, \thmref{thm:main1} and its corollaries follow by bounding the ``arithmetic complexity'' of two ``sufficiently different'' quantum gate sets, and then using those bounds to generate a distribution from a circuit over one gate set that is necessarily far in total variation distance from every distribution of every circuit over the other gate set. Roughly, given a gate set $\G$ that consists solely of algebraic numbers, its \emph{arithmetic complexity} is a measure of how complex-looking the minimal polynomials of the algebraic numbers that comprise $\G$ are (such as the number of non-zero coefficients in the minimal polynomials, or the degrees of the minimal polynomials). These and other measures obey useful inequalities that are discussed in \sref{sec:algebraicnumbertheory}. Interestingly, when applied to standard lightcone arguments for low-depth quantum circuits, it is possible to generate distributions from which only low-depth circuits over gate sets with commensurate algebraic numbers as $\G$ can sample. With this idea, a basic probabilistic argument then yields \thmref{thm:main1} and its corollaries.

\section{Preliminaries}

In this paper, $\{0,1\}^n$ is the set of all $n$-bit strings, $\{0,1\}^*$ is the set of all finite-length strings, $|x|$ is the length of a string $x \in \{0,1\}^*$, $[k]$ is the set $\{1,2,\dots, k\}$, $[0,1]$ is the real closed unit-interval, $\ZZ$ is the set of integers, $\NN$ is the set of positive integers, $\QQ$ is the set of rational numbers, $\CC$ is the complex field, $\overline{\QQ}$ is the field of algebraic numbers in $\CC$, and $\mathbf{U}(n)$ is the unitary group of degree $n$. Additionally, $\log$ is the base-2 logarithm and $\ln$ is the natural logarithm. Throughout, we reserve the script symbols $X$ and $Y$ for random variables, the calligraphic symbols $\D, \P, \Q,$ and $\S$ for distributions or distribution-related objects, and the non-script symbol $\G$ (perhaps with additional decorations) for quantum gate sets. All other notation is defined along the way.

\subsection{Probability Theory}


Let $\P = \{p_x\}_{x}$ and $\Q = \{q_x\}_{x}$ be discrete probability distributions. Recall that the \emph{total variation distance} between $\P$ and $\Q$ is 
$$
\delta(\P, \Q) \defeq \frac{1}{2}\sum_{x} \left|p_x - q_x\right|.
$$
Among the many nice properties of the TVD is the following, which is a straightforward generalization of the Direct Product Lemma of Sahai and Vadhan \cite{SV03}.

\begin{lemma}[Lemma 3.4 in \cite{SV03}]
\label{lem:TVDlemma}
Let $\P_1, \dots, \P_k, \Q_1, \dots, \Q_k$ be discrete probability distributions for which there exists $\eps > 0$ such that for all $i \in [k]$, $\delta(\P_i,\Q_i) \geq \eps$. Then,
$$
\delta\left(\bigotimes_{i \in [k]} \P_i, \bigotimes_{i \in [k]} \Q_i\right) \geq 1 - 2\exp\left(-k \eps^2 / 2\right).
$$
\end{lemma}

\subsection{Gate Sets and Quantum Circuits}

We now recall several basic notions from the theory of quantum circuits.

\begin{definition}
An \emph{$r$-qubit gate set} $\G$ is a finite subset of $\bigcup_{\ell \in [r]}\mathbf{U}(2^\ell)$ for some fixed $r \geq 1$ called the \emph{arity of $\G$}. The \emph{gate entries of $\G$} is the collection of all matrix elements that comprise the gates in $\G$, together with their complex conjugates.\footnote{For example, the gate entries of the Clifford gate set $\G_{\text{Clifford}} \defeq \{H, S, \mathrm{CNOT}\}$ are $0, 1, i, -i, \frac{1}{\sqrt{2}}$, and $-\frac{1}{\sqrt{2}}.$} We say that $\G$ is \emph{algebraic} iff all of the gate entries of $\G$ belong to $\overline{\QQ}$. We say that $\G$ is \emph{universal} iff $\G$ contains at least one entangling gate and there exists $\ell \in [r]$ such that, modulo global phases, the set generated by $\G \cap \mathbf{U}(2^\ell)$ is dense in $\mathbf{U}(2^\ell)$ with respect to the operator norm topology.\footnote{Although this is the definition of universality we adopt in this paper, our main results also apply to more general definitions of universality, including \emph{computationally} universal gate sets like $\{H, \Toffoli\}$ \cite{Shi03, Aha03}.}
\end{definition}

Therefore, every gate set considered in this paper is finite and has bounded fan-in and fan-out at most the arity $r$. Also, note that if $\G$ is universal, then necessarily $r \geq 2$, for otherwise $\G$ would not contain an entangling gate.

\begin{definition}
Let $\G$ be an $r$-qubit gate set. An \emph{$m$-qubit $\G$-circuit $Q$} is an operator in $\mathbf{U}(2^m)$ that admits the matrix product decomposition $Q = U_{d} \cdots U_1$, where each $U_i \in \mathbf{U}(2^m)$ admits the tensor product decomposition $U_i = \bigotimes_{j = 1}^{m_i} g_j$, where $g_j \in \G \cup \{I_2\}$, $m_i \leq m$, and $I_2$ is the $2 \times 2$ identity matrix. The total number of gates in $\G$ that make up $Q$ is the \emph{size of $Q$}, denoted $\size(Q)$, and $d$ is the \emph{depth of $Q$}, denoted $\depth(Q)$.
\end{definition}

Given an $m$-qubit quantum circuit $Q$, we write $(X_1, \dots, X_m) \sim \D_Q$ for the $m$-bit joint random variable $(X_1, \dots, X_m)$ that is distributed according to a computational basis measurement of the state $Q \ket{0^m}$. Here, $X_i$ is the Bernoulli random variable that is distributed according to a computational basis measurement of the $i$th qubit of the state $Q\ket{0^m}$. More generally, given an $n \leq m$ element ordered list $I = (i_1, \dots, i_n)$ of output qubits, we write $(X_{i_1}, \dots, X_{i_n}) \sim \D_Q^{I}$ for the $n$-bit joint random variable that is the marginal distribution of $\D_Q$ over the qubits in $I$.

\subsection{Universal Gate Sets and Quantum Compilation} 

Evidently, not all gate sets are the same. However, given sufficient depth, all universal gate sets are essentially the same, at least from a computational point of view. This follows from the Solovay--Kitaev theorem (as well as some of its more modern variants, e.g., its inverse-free version \cite{BG21}).

\begin{proposition}[Appendix 3 in \cite{NC11}]
Let $\G_1$ and $\G_2$ be universal gate sets, not necessarily of the same arity. Then, for all $\eps > 0$ and all $m$-qubit $\G_1$-circuits $Q_1$, there exists an $m$-qubit $\G_2$-circuit $Q_2$ such that:
\begin{enumerate}[(i)]
\item $\delta(\D_{Q_1}, \D_{Q_2}) < \eps$,
\item $\depth(Q_2) = O\big(\depth(Q_1) \cdot \polylog(\size(Q_1) / \eps)\big)$,\footnote{In Theorem 13.5 of their book \cite{KSV02}, Kitaev, Shen, and Vyalyi prove that this bound can be significantly improved for specific choices of the gate set $\G_2$.}
\item a description of $Q_2$ can be generated in time $O\big(\size(Q_1) \cdot \polylog(\size(Q_1) / \eps)\big)$.
\end{enumerate}
\end{proposition}

Therefore, given a quantum circuit family over one universal gate set, one can efficiently compile another quantum circuit family over a different universal gate set such that the two circuit families output distributions that are close in TVD, but with a non-trivial depth overhead. This is analogous to how, classically, every functionally complete set like $\{AND, OR, NOT\}$ is just as good as any other. The difference, of course, is that classically any functionally complete set can be simulated with any other in \emph{constant} depth \cite{Vol99}, but quantumly one apparently needs more than constant depth. Indeed, Kitaev, Shen, and Vyalyi proved that even if one judiciously chooses a good ``standard'' basis $\G_2$ (e.g., $\{H, S, T, \mathrm{CNOT}\}$), then an $\eps$-approximation of a circuit $Q_1$ over a universal gate set $\G_1$ by a circuit $Q_2$ with ancillae over the ``standard'' universal gate set $\G_2$ still uses $O\big(\depth(Q_1) \cdot \poly(\log\log( \size(Q_1) / \eps))\big)$ depth \cite{KSV02}, and recently Vasconcelos improved this to $O\big(\depth(Q_1) \cdot \log\log (\size(Q_1) / \eps)\big)$ \cite{Vas26}. Consequently, unlike classical circuits, it is not obvious if low-depth quantum circuits over one universal gate set can simulate the output statistics of a low-depth quantum circuit over a different universal gate set. Indeed, we will shortly prove that they cannot.

\subsection{Sampling Problems and $\SampQNC^d$}

Computational problems come in a variety of types, with perhaps the most well-known being decision problems. In this paper, however, we are strictly concerned with sampling problems.

\begin{definition}
A \emph{sampling problem $\S$} is a countable collection of discrete probability distributions $\S = (\S_n)_{n}$, where $\S_n$ is distributed over $\{0,1\}^{n}$.
\end{definition}

Collections of sampling problems constitute \emph{sampling complexity classes}. For example, the classes $\mathsf{SampBPP}$ and $\SampBQP$ consist of the sampling problems that can be ``solved'' in a certain sense on efficient classical and quantum computers, respectively \cite{AA11}. Here, we are interested in the set of sampling problems that can be solved with low-depth quantum circuits.

\begin{definition}
Let $\G$ be a gate set, let $\eps : \NN \rightarrow [0,1]$, and let $d : \NN \rightarrow \NN$. The class $\SampQNC^d_\eps(\G)$ consists of all sampling problems $\S = (\S_n)_{n}$ for which there exist polynomials $p$ and $q$ and a deterministic logarithmic-space Turing machine $M$ such that for all $n \in \NN$:
\begin{enumerate}[(i)]
\item $M(0^{n})$ outputs a pair $(Q_n, I_n)$, where $Q_n$ is a $p(n)$-qubit $\G$-circuit such that $\size(Q_{n}) \leq q(n)$ and $\depth(Q_{n}) \leq d(n)$, and $I_n = (i_1, \dots, i_n)$ is an ordered tuple of distinct elements of $[p(n)]$ that specify the output qubits,
\item $\delta(\D_{Q_{n}}^{I_n}, \S_n) \leq \eps(n)$.
\end{enumerate}
\end{definition}

In this definition, condition (i) enforces that the circuit family $(Q_n)_{n}$ is \emph{uniform}, i.e., that a faithful description of the $n$th circuit in the family can be efficiently generated given the input size $n$. On the other hand, condition (ii) defines what it means to ``solve'' the sampling problem $\S$; in this case, that the output distribution of $Q_{n}$ is ``close'' in TVD to the target distribution $\S_n$. This definition is a simple circuit-based modification of the definition of the class $\SampBQP$ given in \cite{AA11}. 

Evidently, if $\G_1 \subseteq \G_2$, then for all $\eps < 1$ and all $d : \NN \rightarrow \NN$, $\SampQNC^d_\eps(\G_1) \subseteq \SampQNC^d_\eps(\G_2)$. Likewise, if for all $g \in \G_1$ there exists a depth-$d$ circuit $Q_g$ over $\G_2$ such that $Q_g = g$, then $\SampQNC^{O(1)}_\eps(\G_1) \subseteq \SampQNC^{O(d)}_\eps(\G_2)$. However, if all we know is that $\G_1$ and $\G_2$ are universal, then we cannot immediately conclude that $\SampQNC^{O(1)}_\eps(\G_1) \subseteq \SampQNC^{O(d)}_\eps(\G_2)$, even for large $\eps$. Indeed, unlike the classes $\SampBQP(\G_1)$ and $\SampBQP(\G_2)$, which are equal for all universal gate sets $\G_1$ and $\G_2$, the Solovay--Kitaev theorem does not guarantee equality between sufficiently low-depth quantum circuit classes.

\subsection{Algebraic Number Theory}
\label{sec:algebraicnumbertheory}

The main idea in this paper is that algebraic number theory---in particular, measures of \emph{arithmetic complexity}---can be used to bound the output distributions of two ``sufficiently different'' low-depth quantum circuits. In this section, we introduce these ideas, and in the next section, we show how these ideas apply to low-depth quantum circuits. Incidentally, an excellent reference for many of these ideas is Chapter 3 of Waldschmidt's book \cite{Wal00}.

Given $\gamma_1, \dots, \gamma_k \in \overline{\QQ}$, let $\QQ(\gamma_1, \dots, \gamma_k)$ be the smallest subfield of $\CC$ containing both $\QQ$ and the numbers $\gamma_1, \dots, \gamma_k$, and, as is notationally standard, let $[\QQ(\gamma_1, \dots, \gamma_k) : \QQ]$ be the dimension of $\QQ(\gamma_1, \dots, \gamma_k)$ as a $\QQ$-vector space, i.e.,
$$
[\QQ(\gamma_1, \dots, \gamma_k) : \QQ] \defeq \dim_{\QQ}\big(\QQ(\gamma_1, \dots, \gamma_k)\big).
$$
Furthermore, let $\ZZ[x_1, \dots, x_k]$ be the ring of polynomials in the $k$ indeterminants $x_1, \dots, x_k$ with integer coefficients. Recall that the \emph{minimal polynomial} of $\alpha \in \overline{\QQ}$ is the univariate polynomial $P_\alpha \in \ZZ[x]$ of lowest positive degree, with coprime coefficients and positive leading coefficient, such that $P_\alpha(\alpha) = 0$. As the next definition shows, minimal polynomials are the starting point for generalizing many properties of polynomials to properties of algebraic numbers.

\begin{definition}
Let $\alpha \in \overline{\QQ}$. The \emph{algebraic degree of $\alpha$} (or simply the \emph{degree of $\alpha$}) is the degree of its minimal polynomial $P_\alpha$, i.e., $\deg(\alpha) \defeq \deg(P_\alpha)$.
\end{definition}

Interestingly, it is easy to show that for all algebraic numbers $\alpha$, the set $\{1, \alpha, \dots, \alpha^{\deg(\alpha) - 1}\}$ is a basis for $\QQ(\alpha)$. Therefore, the degree of $\alpha$ equals the dimension of $\QQ(\alpha)$.

\begin{lemma}
\label{lem:degreelemma}
For all $\alpha \in \overline{\QQ}$, $\deg(\alpha) = [\QQ(\alpha) : \QQ]$.
\end{lemma}

Similarly, it is straightforward to show that for any polynomial $P \in \ZZ[x_1, \dots, x_k]$ that is evaluated on a tuple of algebraic numbers $\gamma_1, \dots, \gamma_k \in \overline{\QQ}$, the vector space $\QQ(P(\gamma_1, \dots, \gamma_k))$ is a subspace of $\QQ(\gamma_1, \dots, \gamma_k)$, which itself is the image of the $\QQ$-linear surjection $\varphi : \QQ(\gamma_1) \otimes \cdots \otimes \QQ(\gamma_k) \rightarrow \QQ(\gamma_1, \dots, \gamma_k)$ defined by $\varphi : a_1 \otimes \cdots \otimes a_k \mapsto a_1 \dots a_k$. As a consequence, the dimensions of these spaces satisfy the following set of inequalities, the first of which is a corollary of the more general ``tower law'' of field extensions \cite{Wal00}.

\begin{lemma}
\label{lem:towerlaw}
For all $\gamma_1, \dots, \gamma_k \in \overline{\QQ}$ and all $P \in \ZZ[x_1, \dots, x_k]$, 
$$
[\QQ(P(\gamma_1, \dots, \gamma_k)) : \QQ] \leq [\QQ(\gamma_1, \dots, \gamma_k) : \QQ] \leq \prod_{i \in [k]} [\QQ(\gamma_i) : \QQ].
$$
In other words, with $\alpha \defeq P(\gamma_1, \dots, \gamma_k)$,
$$
\deg(\alpha) \leq [\QQ(\gamma_1, \dots, \gamma_k) : \QQ] \leq \prod_{i \in [k]} \deg(\gamma_i).
$$
\end{lemma}

A particularly interesting field is $\QQ(\zeta_p)$, where $\zeta_p \defeq e^{2\pi i/p}$ is a $p$th root of unity. In this case, $\QQ(\zeta_p)$ is called a \emph{cyclotomic field}. Cyclotomic fields obey several remarkable properties, such as the following elementary (albeit difficult to prove) fact.

\begin{lemma}[Lemma 5.9 in \cite{Mil22}]
\label{lem:totientlemma}
For all $p \in \NN$, $[\QQ(\zeta_p) : \QQ] = \varphi(p)$, where $\varphi$ is Euler's totient function.
\end{lemma}

This lemma implies the following fact about the cyclotomic-adjacent field $\QQ(\zeta_p + \zeta_p^{-1})$, which will turn out to be essential in the proof of \thmref{thm:main1}.

\begin{lemma}
\label{lem:primelemma}
For all $\gamma_1, \dots, \gamma_k \in \overline{\QQ}$, there exists a prime $p$ for which $\QQ(\zeta_p + \zeta_p^{-1}) \not\subseteq \QQ(\gamma_1, \dots, \gamma_k)$.
\end{lemma}

\begin{proof}
Suppose for contradiction that $\QQ(\zeta_p + \zeta_p^{-1}) \subseteq \QQ(\gamma_1, \dots, \gamma_k)$ for all primes $p$. Let $p$ be the least prime for which $p - 1 > 2N$, where $N \defeq [\QQ(\gamma_1, \dots, \gamma_k) : \QQ]$. Since $\QQ(\zeta_p + \zeta_p^{-1}) \subseteq \QQ(\gamma_1, \dots, \gamma_k)$, it holds that $[\QQ(\zeta_p + \zeta_p^{-1}) : \QQ] \leq N$. Therefore, there exists a polynomial $P \in \ZZ[x]$ of degree at most $N$ such that $P(\zeta_p + \zeta_p^{-1}) = 0$. Consequently, $\zeta_p^N \cdot P(\zeta_p + \zeta_p^{-1}) = 0$ as well, so the polynomial $Q = x^N \cdot P(x + x^{-1}) \in \ZZ[x]$ has degree at most $2N$ and satisfies $Q(\zeta_p) = 0$. Therefore, $[\QQ(\zeta_p) : \QQ] \leq 2N$. However, since $p$ is prime, $[\QQ(\zeta_p) : \QQ] = p - 1$ by \lemref{lem:totientlemma}. Hence, $p - 1 \leq 2N$, which contradicts the definition of $p$.
\end{proof}

In this paper, we are particularly interested in the ``arithmetic complexity'' of an algebraic number. Roughly speaking, the more complex-looking the minimal polynomial of an algebraic number is, the greater its arithmetic complexity. Formally, this idea is captured by the \emph{height} and \emph{length} of the minimal polynomial of that algebraic number, which are just two of many measures of arithmetic complexity, algebraic degree being another.

\begin{definition}
Let $P = a_0 + a_1x + \cdots + a_d x^d \in \ZZ[x]$ be a univariate polynomial that factorizes over $\CC$ as $P = \sigma_0(x - \sigma_1)(x - \sigma_2) \cdots (x - \sigma_k)$, where $\sigma_0, \dots, \sigma_k \in \CC$. The quantities
$$
L(P) \defeq \sum_{j = 0}^d |a_j|, \quad M(P) \defeq |\sigma_0| \prod_{i \in [k]} \max(1, |\sigma_i|), \quad \text{and} \quad h(P) \defeq \frac{1}{\deg(P)} \ln M(P)
$$
are called the \emph{size of $P$}, the \emph{Mahler measure of $P$}, and the \emph{absolute logarithmic height of $P$} (or simply the \emph{height of $P$}), respectively. Given $\alpha \in \overline{\QQ}$ with minimal polynomial $P_\alpha \in \ZZ[x]$, the \emph{size}, \emph{Mahler measure}, and \emph{height of $\alpha$} are defined as $L(\alpha) \defeq L(P_\alpha)$, $M(\alpha) \defeq M(P_\alpha)$, and $h(\alpha) \defeq h(P_\alpha)$, respectively. Finally, for a multivariate polynomial
$$
Q = \sum_{i_1 + \cdots + i_k \leq d}a_{i_1, \dots, i_k} x_1^{i_1} \dots x_k^{i_k} \in \ZZ[x_1, \dots, x_k],
$$
the \emph{length of $Q$} is defined as in the univariate case, i.e., as the sum of the magnitude of all of its coefficients:\footnote{The Mahler measure and height also admit multivariate generalizations. See \cite{Wal00}.}
$$
L(Q) \defeq \sum_{i_1 + \cdots + i_k \leq d} |a_{i_1, \dots, i_k}|.
$$
\end{definition}

An immediate consequence of these definitions is \emph{Liouville's inequality}, which gives a lower bound on the magnitude of any non-zero algebraic number in terms of its height and degree.

\begin{lemma}[Liouville's Inequality, \cite{Wal00}]
\label{lem:liouville}
For all non-zero $\alpha \in \overline{\QQ}$, $|\alpha| \geq \exp(-\deg(\alpha) \cdot h(\alpha))$.
\end{lemma}
\begin{proof}
Fix $\alpha \in \overline{\QQ}$, let $P_\alpha \in \ZZ[x]$ be its minimal polynomial, and let $d = \deg(\alpha)$. Then, $P_\alpha$ factorizes over $\CC$ as $P_\alpha = \sigma_0 \prod_{i \in [d]} (x - \sigma_i)$, where $\sigma_0, \dots, \sigma_{d} \in \CC$ and $\sigma_1 = \alpha$. Since $P_\alpha \in \ZZ[x]$ and $\alpha \neq 0$, $P(0) \in \ZZ$. In fact, $P_\alpha(0) \neq 0$ because it is the \emph{minimal} polynomial of $\alpha$, which implies $a_0 \neq 0$ in the sum representation $P_\alpha = a_0 + a_1x + \cdots + a_{d}x^d$. Therefore, 
\begin{align*}
1 &\leq |P(0)|\\ 
& = |\sigma_0| \prod_{i \in [d]} |\sigma_i|\\
& \leq |\sigma_0| \cdot |\alpha| \prod_{i = 2}^d\max(1, |\sigma_i|)\\
& \leq |\alpha| \cdot |\sigma_0| \prod_{i \in [d]}\max(1, |\sigma_i|)\\
&= |\alpha| \cdot M(\alpha).
\end{align*}
In other words, $1 / |\alpha| \leq M(\alpha)$, so
\begin{align*}
-\ln |\alpha| &\leq d \cdot \frac{1}{d}\ln M(\alpha)\\
& = d \cdot h(\alpha),
\end{align*}
as desired.
\end{proof}

Shortly, we will use Liouville's inequality to bound the difference between any two algebraic numbers. Before this, however, we present a very useful inequality that bounds the height of a multivariate polynomial that is evaluated at several algebraic numbers.\footnote{This inequality is a polynomial generalization of the so-called \emph{height inequalities} $h(\alpha \beta) \leq h(\alpha) + h(\beta)$ and $h(\alpha + \beta) \leq h(\alpha) + h(\beta) + \ln 2$, where $\alpha, \beta \in \overline{\QQ}$, which follow straightforwardly from the definition of $h$ \cite{Wal00}.}

\begin{lemma}[Lemma 3.7 in \cite{BHR24}; see also Section 3.5 in \cite{Wal00}]
\label{lem:polyheightinequality}
For all $\gamma_1, \dots, \gamma_k \in \overline{\QQ}$ and all polynomials $P \in \ZZ[x_1, \dots, x_k]$, 
$$
h(P(\gamma_1, \dots, \gamma_k)) \leq \ln L(P) + \sum_{\ell \in [k]} \deg_{x_\ell}(P) \cdot h(\gamma_\ell),
$$
where $\deg_{x_\ell}(P)$ denotes the degree of $P$ in the variable $x_\ell$.
\end{lemma}

To prove this requires several notions from Diophantine geometry that are not relevant to our main results, so we defer the reader to Section 3.5 of \cite{Wal00} for the complete proof. That said, we note that this inequality is tight. Indeed, with $P = x_1 + x_2$, $\alpha = 1$, and $\beta = 1$, and then using the facts that $h(1) = 0$ and $h(P(1,1)) = h(2) = \ln 2$, the inequality in \lemref{lem:polyheightinequality} is saturated: $h(P(1,1)) \leq \ln 2 + h(1) + h(1) = \ln 2 = h(P(1,1))$. 

Together, Lemmas~\ref{lem:towerlaw}, \ref{lem:liouville}, and \ref{lem:polyheightinequality} imply a powerful lower bound on the difference between any two distinct algebraic numbers in terms of their degrees and heights. This inequality is the key idea behind our main result.

\begin{proposition}[Prop. 2.1 in \cite{BM26}]
\label{prop:liouvillecor}
For all distinct $\alpha, \beta \in \overline{\QQ}$,
$$
|\alpha - \beta| \geq \exp\big[-\deg(\alpha) \deg(\beta)\big(h(\alpha) + h(\beta) + \ln 2\big)\big].
$$
\end{proposition}
\begin{proof}
Fix distinct $\alpha, \beta \in \overline{\QQ}$ and set $P \defeq x_1 - x_2 \in \ZZ[x_1, x_2]$. Then, by \lemref{lem:polyheightinequality},
\begin{align*}
h(P(\alpha, \beta)) &= h(\alpha - \beta)\\
&\leq \ln 2 + h(\alpha) + h(-\beta)\\
&= \ln 2 + h(\alpha) + h(\beta),
\end{align*}
where the last line follows from the fact that $h(-\beta) = h(\beta)$, which itself follows from the definition of $h$. Thus, by Liouville's inequality (\lemref{lem:liouville}),
\begin{align*}
|\alpha - \beta| &\geq \exp\big[-\deg(\alpha - \beta) \cdot h(\alpha - \beta)\big]\\
&\geq \exp\left[-\deg(\alpha - \beta) \big(h(\alpha) + h(\beta) + \ln 2\big)\right].
\end{align*}
Finally, by \lemref{lem:towerlaw}, $\deg(\alpha - \beta) \leq \deg(\alpha) \deg(\beta)$, so 
$$
|\alpha - \beta| \geq \exp\big[-\deg(\alpha) \deg(\beta)\big(h(\alpha) + h(\beta) + \ln 2\big)\big],
$$
as desired.
\end{proof}

We end this section with a natural extension of some of the above ideas to quantum gate sets.

\begin{definition}
Let $\G$ be an algebraic gate set with gate entries $\gamma_1, \dots, \gamma_k$. We define $\QQ(\G)$ as the field $\QQ(\gamma_1, \dots, \gamma_k)$. Correspondingly, the \emph{degree of $\G$} is the dimension of $\QQ(\G)$ as a $\QQ$-vector space, i.e., 
$$
\deg(\G) \defeq [\QQ(\gamma_1, \dots, \gamma_k) : \QQ],
$$
and the \emph{height of $\G$} is the maximum height of $\gamma_1, \dots, \gamma_k$, i.e., $h(\G) \defeq \max_{i \in [k]} h(\gamma_i)$.
\end{definition}

In words, the degree of an algebraic gate set $\G$ measures the complexity of the number field that contains the gate entries of $\G$, and the height of $\G$ measures the arithmetic complexity of the individual gate entries of $\G$. These notions will prove useful when establishing our main results in Section~\ref{sec:mainresults}.

\subsection{An Elementary Lemma}

We now establish a basic asymptotic bound that is relevant to our main results in the next section.

\begin{lemma}
\label{lem:asymptoticlem}
If $r \geq 2$ and $dr^d = o(\log n)$, then for all $C > 0$,
$$
\lim_{n \rightarrow \infty} \frac{n}{r^{2d}} \cdot 2^{-C dr^d} = \infty.
$$
\end{lemma}
\begin{proof}
Fix $C > 0$. Under the stated assumptions, $2^{-C dr^d} = n^{-o(1)}$. Since $r \geq 2$, $\log r \leq r^d$. Therefore,
$$
\log(r^{2d}) = 2d \log r \leq 2dr^d = o(\log n).
$$
Hence, $r^{2d} = n^{o(1)}$. Together, these estimates give
$$
\frac{n}{r^{2d}} \cdot 2^{-C dr^d} = n^{1 - o(1)},
$$
which diverges as $n \rightarrow \infty$.
\end{proof}



\section{Main Results}
\label{sec:mainresults}

In this section, we prove \thmref{thm:main1}. We start with a lightcone argument that shows that low-depth quantum circuits force mutual independences in their statistical outputs. Versions of this fact are well-known and have many proofs (see, e.g., \cite{BGK18, Par22}).

\begin{lemma}
\label{lem:independenceargument}
Let $\G$ be an $r$-qubit gate set. For all $m$-qubit $\G$-circuits $Q$ with depth $d$ and $n \leq m$ output qubits $I = (i_1, \dots, i_n)$, if $n / r^{2d} \geq 1$, then there exists a non-empty subset of output qubits $I^\star \subseteq I$ such that:
\begin{enumerate}[(i)]
\item $|I^\star| \geq n / r^{2d}$,
\item if $(X_{i_1}, \dots, X_{i_n}) \sim \D_Q^{I}$, then the random variables $\{X_i\}_{i \in I^\star}$ are mutually independent.
\end{enumerate}
\end{lemma}

\begin{proof}
Fix an $m$-qubit $\G$-circuit $Q$ and, for all output qubits $i \in I$, let $L_i \subseteq [m]$ be the input qubits in the backward lightcone of $i$. Since every gate in $\G$ acts on at most $r$ qubits and $\depth(Q) = d$, $|L_i| \leq r^d$. Similarly, the forward lightcone of any input qubit contains at most $r^d$ output qubits, so any input qubit belongs to at most $r^d$ of the sets $L_{i_1}, \dots, L_{i_n}$. 

Now consider the graph with vertex set $I$ in which distinct vertices $i, j \in I$ are adjacent iff $L_i \cap L_j \neq \emptyset$. Then, for all $i \in I$, the set $L_i$ contains at most $r^d$ input qubits, and each such input qubit belongs to the backward lightcone of at most $r^d$ output qubits. Thus, $L_i$ intersects at most $r^{2d}$ of the sets $L_j$, including itself. It follows that this graph has maximum degree at most $r^{2d}-1$ and hence a maximum independent set of size at least $|I| / r^{2d} = n / r^{2d} \geq 1$ \cite{Die17}. Therefore, there exists a set of output qubits $I^\star \subseteq I$ satisfying $|I^\star| \geq n / r^{2d}$ and $L_i \cap L_j = \emptyset$ for all distinct $i,j \in I^\star$. Hence, for all distinct $i,j \in I^\star$, the subcircuit of $Q$ that outputs qubit $i$ acts on a disjoint set of qubits from the subcircuit of $Q$ that outputs qubit $j$. Since the input state $\ket{0^m}$ is a product state, it follows that the random variables $\{X_i\}_{i \in I^\star}$ are necessarily mutually independent, as desired.
\end{proof}

Next, we prove that the single-qubit output probability marginals of a $\G$-circuit correspond to evaluating a particular polynomial on the gate entries of $\G$.

\begin{lemma}
\label{lem:polylemmaone}
Let $\G$ be an $r$-qubit algebraic gate set with gate entries $\gamma_1, \dots, \gamma_k$. Then, for all $m$-qubit $\G$-circuits $Q$ with depth $d$ and $n \leq m$ output qubits $I = (i_1, \dots, i_n)$, there exist polynomials $P_{i_1}, \dots, P_{i_n} \in \ZZ[x_1, \dots, x_k]$ such that if $(X_{i_1}, \dots, X_{i_n}) \sim \D_Q^I$, then for all $j \in I$, 
\begin{enumerate}[(i)]
\item $\max_{\ell \in [k]} \deg_{x_\ell}(P_j) \leq 2dm$,
\item $\ln L(P_j) \leq Bdm$ for some constant $B > 0$,
\item and $\Pr[X_j = 1] = P_j(\gamma_1, \dots, \gamma_k)$.
\end{enumerate}
\end{lemma}
\begin{proof}
Fix an output qubit $j \in I$. By definition, $Q$ is an $m$-qubit $\G$-circuit of depth $d$, so it admits the matrix product decomposition $Q = U_d \cdots U_1$, where each $U_i \in \U(2^m)$ admits the tensor product decomposition $U_i = \bigotimes_{j = 1}^{m(i)} g_j$ for $g_j \in \G \cup \{I_2\}$ and $m(i) \leq m$. Consequently, for all $i \in [d]$ and all $u,v \in \{0,1\}^m$, there exists a monomial $R^{(i)}_{uv} \in \ZZ[x_1, \dots, x_k]$ such that:
$$
(U_i)_{uv} = R_{uv}^{(i)}(\gamma_1, \dots, \gamma_k), \quad\quad L(R^{(i)}_{uv}) \leq 1, \quad\quad \text{and} \quad\quad \max_{\ell \in [k]} \left[\deg_{x_\ell}(R^{(i)}_{uv})\right] \leq m.
$$
Therefore, by considering this representation in the matrix product $Q = U_d \cdots U_1$, one finds that for all $u,v \in \{0,1\}^m$, there exists a polynomial $P_{uv} \in \ZZ[x_1, \dots, x_k]$ such that 
$$
Q_{uv} = P_{uv}(\gamma_1, \dots, \gamma_k), \quad\quad L(P_{uv}) \leq 2^{md}, \quad \quad \text{and} \quad\quad \max_{\ell \in [k]}\left[\deg_{x_\ell}(P_{uv})\right] \leq dm.
$$
Consequently, with $P_{uv}^* \in \ZZ[x_1, \dots, x_k]$ equal to $P_{uv}$, but with the indeterminates $x_r$ and $x_s$ swapped iff $\gamma_r$ and $\gamma_s$ are complex conjugates of each other (thereby guaranteeing that the numbers $P_{uv}(\gamma_1, \dots, \gamma_k)$ and $P^*_{uv}(\gamma_1, \dots, \gamma_k)$ are complex conjugates of each other), then the polynomial $P_j \defeq \sum_{u \in \{0,1\}^m, u_j = 1} P_{u0^m} \cdot P_{u0^m}^* \in \ZZ[x_1, \dots, x_k]$ satisfies
$$
\Pr[X_j = 1] = P_j(\gamma_1, \dots, \gamma_k), \quad \quad L(P_j) \leq 2^{3md}, \quad \quad \text{and} \quad\quad \max_{\ell \in [k]} \left[\deg_{x_\ell}(P_j)\right] \leq 2dm,
$$
as desired.
\end{proof}

Because we are ultimately interested in cases when the depth $d$ scales slower than the input size, it is unfortunate that the bounds in \lemref{lem:polylemmaone} explicitly depend on $m$, the number of input qubits, and not simply on the depth $d$ of the circuit. Interestingly, however, such a result can be achieved. To this end, we will show that every single-qubit output marginal of an $m$-qubit, depth $d$ quantum circuit over an $r$-qubit gate set can be exactly simulated by an $r^d$-qubit, depth $d$ quantum circuit over the same gate set. Importantly, this result only pertains to a particular qubit's \emph{marginal} distribution, not the joint distribution of the whole $m$-qubit circuit.

\begin{lemma}
\label{lem:polylemmatwo}
Let $\G$ be an $r$-qubit gate set and let $Q$ be an $m$-qubit $\G$-circuit with depth $d$ and $n \leq m$ output qubits $I = (i_1, \dots, i_n)$. For all $j \in I$, there exist an $\ell$-qubit $\G$-circuit $R_j$ with depth at most $d$, $\ell \leq r^d$, and a single output qubit $i^\star$ such that if $(X_{i_1}, \dots, X_{i_n}) \sim \D_Q^I$ and $Y \sim D_{R_j}^{i^\star}$, then $\Pr[X_j = 1] = \Pr[Y = 1]$.
\end{lemma}

\begin{proof}
Fix an output qubit $j \in I$ and let $\Pi_j$ be the projector corresponding to measuring $\ket{1}$ on output qubit $j$. Then,
$$
\Pr[X_j = 1] = \bra{0^m}Q^\dagger \Pi_j Q \ket{0^m}.
$$
For every layer $\ell \in [d]$ of $Q$, any gate whose support is disjoint from the support of the backward-evolved projector of $\Pi_j$ at layer $\ell$ will commute with that projector, and will therefore have no effect on the probability above. Therefore, if $R_j$ is the subcircuit of $Q$ consisting only of gates in the backward lightcone of $j$, and $i^\star$ denotes the output qubit in $R_j$ that corresponds to the output qubit $j$ in $Q$, then
$$
Q^\dagger \Pi_j Q = R_j^\dagger \Pi_{i^\star} R_j \otimes I_{[m] \backslash L_j},
$$
where $L_j$ is the set of input qubits in the backward lightcone of $j$ and $I_{[m] \backslash L_j}$ is the identity operator on all qubits not in the backward lightcone of $j$. Consequently,
\begin{align*}
\Pr[X_j = 1] &= \bra{0^m}Q^\dagger \Pi_j Q \ket{0^m}\\
& = \bra{0^{|L_j|}} R_j^\dagger \Pi_{i^\star} R_j \ket{0^{|L_j|}}\\
&= \Pr[Y = 1].
\end{align*}
Finally, since every gate in $\G$ acts on at most $r$ qubits and $\depth(Q) = d$, $|L_j| \leq r^d$. Therefore, $R_j$ acts on at most $r^d$ qubits, and, by construction, $\depth(R_j) \leq d$, as desired.
\end{proof}

Together, Lemmas~\ref{lem:polylemmaone} and \ref{lem:polylemmatwo} entail the following proposition, which is a stronger version of \lemref{lem:polylemmaone}, at least for low-depth circuits.

\begin{proposition}
\label{prop:mainprop}
Let $\G$ be an $r$-qubit algebraic gate set with gate entries $\gamma_1, \dots, \gamma_k$. Then, for all $m$-qubit $\G$-circuits $Q$ with depth $d$ and $n \leq m$ output qubits $I = (i_1, \dots, i_n)$, there exist polynomials $P_{i_1}, \dots, P_{i_n} \in \ZZ[x_1, \dots, x_k]$ such that if $(X_{i_1}, \dots, X_{i_n}) \sim \D_Q^I$, then for all $j \in I$,
\begin{enumerate}[(i)]
\item $\max_{\ell \in [k]} \deg_{x_\ell}(P_j) \leq 2dr^d$,
\item $\ln L(P_j) \leq Bdr^d$ for some constant $B > 0$,
\item and $\Pr[X_j = 1] = P_j(\gamma_1, \dots, \gamma_k)$.
\end{enumerate}
\end{proposition}

Together, Propositions~\ref{prop:liouvillecor} and \ref{prop:mainprop} and Lemmas~\ref{lem:towerlaw} and \ref{lem:polyheightinequality} imply a powerful lower bound on the difference between the output probability of a $\G$-circuit and any algebraic number not in $\QQ(\G)$.

\begin{lemma}
\label{lem:essentialbound}
Let $\G$ be an $r$-qubit algebraic gate set and let $\alpha \in \overline{\QQ} \backslash \QQ(\G)$.\footnote{In fact, the condition $\alpha \in \overline{\QQ} \backslash \QQ(\G)$, which also appears in \propref{prop:mainprop2} below, is sufficient but not necessary. Indeed, this condition is used to ensure that no $\G$-circuit can output a marginal probability equal to $\alpha$, but of course this is possible even if $\alpha \in \QQ(\G)$, at least for some gate sets $\G$. For example, if $\G = \{\mathrm{CNOT}, H, T\}$ is the Clifford + $T$ gate set, then every marginal is in the ring $\ZZ[\sqrt{2}, \frac{1}{2}] \subsetneq \QQ(\G)$. Thus, in this case, one can take $\alpha \in \QQ(\G) \backslash \ZZ[\sqrt{2}, \frac{1}{2}]$ and the proofs will proceed unchanged. We thank Daniel Tobias for pointing this out.} There exists a constant $C > 0$, depending on $\alpha$ and $\G$ only, such that for all $m$-qubit $\G$-circuits $Q$ with depth $d$ and $n \leq m$ output qubits $I = (i_1, \dots, i_n)$, if $(X_{i_1}, \dots, X_{i_n}) \sim \D_Q^I$, then, for all $j \in I$, the marginal probability $a_j \defeq \Pr\left[X_j = 1\right]$ satisfies $|a_j - \alpha| \geq 2^{-Cdr^d}$.
\end{lemma}
\begin{proof}
Fix an output qubit $j \in I$ and let $P_j \in \ZZ[x_1, \dots, x_k]$ be the polynomial that exists by \propref{prop:mainprop} and that satisfies the three conditions listed there. Then, since $a_j$ and $\alpha$ are distinct algebraic numbers, it follows from \propref{prop:liouvillecor} that
$$
|a_j - \alpha| \geq \exp\big[-\deg(\alpha) \deg(a_j) \big(h(\alpha) + h(a_j) + \ln 2\big)\big].
$$
We will now bound all the terms in this expression by quantities that depend solely on $\alpha$ and $\G$. First, since $a_j = P_j(\gamma_1, \dots, \gamma_k)$ (property (iii) of $P_j$ in \propref{prop:mainprop}), it follows from \lemref{lem:towerlaw} that $\deg(a_j) \leq \deg(\G)$. Therefore,
$$
|a_j - \alpha| \geq \exp\big[-\deg(\alpha) \deg(\G) \big(h(\alpha) + h(a_j) + \ln 2\big)\big].
$$
Second, it follows from \lemref{lem:polyheightinequality} that
$$
h(a_j) = h(P_j(\gamma_1, \dots, \gamma_k)) \leq \ln L(P_j) + \sum_{\ell \in [k]} \deg_{x_\ell}(P_j) \cdot h(\gamma_\ell).
$$
Therefore, using the fact that $h(\gamma_\ell) \leq h(\G)$ for all $\ell \in [k]$, as well as properties (i) and (ii) of $P_j$ in \propref{prop:mainprop}, we find that
\begin{align*}
h(a_j) & \leq Bdr^d + k \cdot \max_{\ell \in [k]} \left[\deg_{x_\ell}(P_j)\right] \cdot h(G)\\
& \leq Bdr^d + k \cdot 2dr^d \cdot h(G)\\
& = B'dr^d
\end{align*}
where $B' \defeq B + 2kh(\G) > 0$ is a constant that depends on $\G$ only. Altogether, then,
\begin{align*}
|a_j - \alpha| &\geq \exp\big[-\deg(\alpha) \deg(a_j) (h(\alpha) + h(a_j) + \ln 2)\big]\\
&\geq \exp\left[-\deg(\alpha) \deg(\G) \left(h(\alpha) + B'dr^d + \ln 2\right)\right]\\
&\geq \exp\left[-\deg(\alpha) \deg(\G) \left(h(\alpha)dr^d + B'dr^d + dr^d \ln 2\right)\right]\\
&\geq \exp\left[-B''d r^d\right]\\
&\geq 2^{-Cd r^d},
\end{align*}
where $B'' \defeq \deg(\alpha) \deg(\G) \left(h(\alpha) + B' + \ln 2\right) > 0$ and $C > 0$ are constants that depend on $\alpha$ and $\G$ only. 
\end{proof}

For a sufficiently low-depth $\G$-circuit $Q$, this lower bound implies that the output distribution of $Q$ is far from any product Bernoulli distribution whose probability of success lies in $\overline{\QQ} \backslash \QQ(\G)$. 

\begin{proposition}
\label{prop:mainprop2}
Let $\G$ be an $r$-qubit algebraic gate set and let $\alpha \in \overline{\QQ} \cap [0,1] \backslash \QQ(\G)$. There exists a constant $C > 0$, depending on $\alpha$ and $\G$ only, such that for all $m$-qubit $\G$-circuits $Q$ with depth $d$, $n \leq m$ output qubits $I = (i_1, \dots, i_n)$, and $n / r^{2d} \geq 1$,
$$
\delta\left(\D_Q^I, \Bernoulli(\alpha)^{\otimes n}\right) \geq 1 - 2\exp\left(-\frac{1}{2} \cdot \frac{n}{r^{2d}} \cdot 2^{-C dr^d}\right).
$$
\end{proposition}
\begin{proof}
By \lemref{lem:independenceargument}, there exists a non-empty subset of output qubits $I^\star \subseteq I$ such that $|I^\star| \geq n / r^{2d}$ and $(X_{i_1}, \dots, X_{i_n}) \sim \D_Q^{I}$ implies that the random variables $\{X_i\}_{i \in I^\star}$ are mutually independent. Since $n / r^{2d} \geq 1$ by assumption, $I^\star$ is non-empty. Therefore, with $a_i \defeq \Pr[X_i = 1]$ for each $i \in I^\star$, it holds that
$$
\D_Q^{I^{\star}} = \bigotimes_{i \in I^\star} \Bernoulli(a_i).
$$
Moreover, by \lemref{lem:essentialbound}, there exists a constant $C' > 0$, depending on $\alpha$ and $\G$ only, such that for all $i \in I^\star$, 
$$
\delta\big(\Bernoulli(a_i), \Bernoulli(\alpha)\big) = |a_i - \alpha| \geq 2^{-C'dr^d}.
$$
Consequently, 
\begin{align*}
\delta\left(\D_Q^{I}, \Bernoulli(\alpha)^{\otimes n}\right) &\geq \delta\left(\D_Q^{I^{\star}}, \Bernoulli(\alpha)^{\otimes |I^\star|}\right)\\
&= \delta\left(\bigotimes_{i \in I^\star}\Bernoulli(a_i), \Bernoulli(\alpha)^{\otimes |I^\star|}\right)\\
&\geq 1 - 2\exp\left(-\frac{1}{2} \cdot |I^\star| \cdot \left(2^{-C'dr^d}\right)^2\right)\\
&\geq 1 - 2\exp\left(-\frac{1}{2} \cdot \frac{n}{r^{2d}} \cdot 2^{-Cdr^d}\right),
\end{align*}
where $C \defeq 2C' > 0$, the first inequality follows from the fact that marginalization does not increase the TVD, the second inequality follows from \lemref{lem:TVDlemma}, and the third inequality follows from the bound $|I^\star| \geq n / r^{2d}$.
\end{proof}

We now have everything we need to prove \thmref{thm:main1}.

\mainthmone*

\begin{proof}
Let $\gamma_1, \dots, \gamma_k$ be the gate entries of $\G_1$. Since $\G_1$ is algebraic, $\gamma_1, \dots, \gamma_k \in \overline{\QQ}$. Therefore, by \lemref{lem:primelemma}, there exists a prime $p$ for which $\QQ(\zeta_p + \zeta_p^{-1}) \not\subseteq \QQ(\G_1)$. Let $p$ be the least such prime and set $\G_2 \defeq \{H, P_p\}$, where
$$
P_p \defeq
\begin{pmatrix}
1 & 0\\
0 & \zeta_p
\end{pmatrix}.
$$
Evidently, $\G_2$ is algebraic and non-universal.\footnote{One may alternatively assume that $\G_2$ is universal by taking, for example, $\G_2 \defeq \{T, \mathrm{CNOT}\} \cup \{H, P_p\}$.} Finally, let $Q'=(Q'_n)_n$ be the uniform depth-$3$ $\G_2$-circuit family defined by $Q'_{n} \defeq (H P_p H)^{\otimes n}$. Then, $Q'_n$ \emph{exactly} samples from 
$$
\S_{n} \defeq \Bernoulli\left(\alpha\right)^{\otimes n},
$$
where $\alpha \defeq \sin^2 \pi / p$. Hence, $\S \defeq (\S_{n})_n \in \SampQNC^{O(1)}_0(\G_2)$. Moreover, $2 - 4\alpha = \zeta_p + \zeta_p^{-1}$, so $\QQ(\alpha) = \QQ(\zeta_p + \zeta_p^{-1})$, which, by the definitions of $\alpha$ and $p$, implies $\alpha \in \overline{\QQ} \cap [0,1] \backslash \QQ(\G_1)$.

Now, fix $\eps < 1$ and suppose for contradiction that $\S \in \SampQNC^d_\eps(\G_1)$. Then, there exist polynomials $q$ and $s$ and a deterministic logarithmic-space Turing machine $M$ such that for all $n \in \NN$, $M(0^{n})$ outputs a pair $(Q_n, I_n)$, where $Q_n$ is a $q(n)$-qubit $\G_1$-circuit such that $\size(Q_{n}) \leq s(n)$ and $\depth(Q_{n}) \leq d(n)$, $I_n = (i_1, \dots, i_n)$ is an ordered tuple of distinct elements of $[q(n)]$ that specifies the output qubits, and
\begin{equation}
\delta\left(\D_{Q_{n}}^{I_n}, \S_{n}\right) \leq \eps.
\label{eq:TVDequation}
\end{equation}
However, since $r^{2d} = o(\log^2 n) = o(n)$, meaning $n / r^{2d} \geq 1$ eventually, and $\alpha \in \overline{\QQ} \cap [0,1] \backslash \QQ(\G_1)$, \propref{prop:mainprop2} implies that there is a constant $C > 0$, depending on $\alpha$ and $\G_1$ only, such that
\begin{align*}
\delta\left(\D_{Q_n}^{I_n}, \S_{n}\right) &= \delta\left(\D_{Q_n}^{I_n}, \Bernoulli(\alpha)^{\otimes n}\right)\\
&\geq 1 - 2\exp\left(-\frac{1}{2} \cdot \frac{n}{r^{2d}} \cdot 2^{-C dr^d}\right).
\end{align*}
Finally, since $dr^d = o(\log n)$ and $r \geq 2$ (otherwise $\G_1$ would not be universal), it follows from \lemref{lem:asymptoticlem} that the argument inside the exponential diverges to $-\infty$ as $n \rightarrow \infty$. Consequently, for sufficiently large $n$, $\delta(\D_{Q_{n}}^{I_n}, \S_{n}) > \eps$, which contradicts \eref{eq:TVDequation}. Therefore, $\S \not \in \SampQNC^d_\eps(\G_1)$, which implies $\SampQNC^{O(1)}_0(\G_2) \not\subseteq \SampQNC^d_\eps(\G_1)$, as desired.
\end{proof}

\section{Discussion}

In this paper, we proved that the set of sampling problems that low-depth quantum circuits can solve is a function of the underlying gate set. In particular, we showed that for all $\eps < 1$, the class $\SampQNC^d_\eps$ of distributions from which log-space-uniform, polynomial-size, and depth $d$ quantum circuits can sample within total variation distance $\eps$ is a function of the underlying $r$-qubit gate set whenever $dr^d = o(\log n)$. 

Our results have several consequences. First, as explained in \sref{sec:introduction}, our results suggest that established unconditional advantages of shallow quantum circuits over shallow classical circuits may, in fact, depend on the underlying gate set. In particular, our results show that there exist universal gate sets $\G_1$ and $\G_2$ for which $\SampQNC^{O(1)}_{\eps} (\G_1) \neq \SampQNC^{O(1)}_{\eps} (\G_2)$. Therefore, our results prove that an unconditional separation between $\SampQNC^{O(1)}_\eps(\G)$ and its classical analogue for \emph{some} universal gate set $\G$ is not enough to establish an unconditional separation between $\SampQNC^{O(1)}_{\eps} (\G)$ and its classical analogue for \emph{all} universal gate sets $\G$.

Second, our results establish a fundamental $\log\log n$-depth barrier for \emph{computational} quantum compilation. Specifically, the Solovay--Kitaev theorem guarantees that the output distribution of a circuit family over one universal gate set $\G_1$ can be simulated to constant error by a circuit family over a different universal gate set $\G_2$. However, this simulation is done gate-by-gate and incurs a non-trivial depth overhead of $\poly(\log \log n)$ \cite{HRC02, KSV02, NC11}. Thus, one is left wondering if there is a more clever way to simulate the output statistics of circuits over $\G_1$ by circuits over $\G_2$ that is perhaps not gate-by-gate and, more importantly, that uses less depth. Indeed, while this may be possible at depths below $\poly(\log \log n)$, our results show that it is definitely not possible at depths below $\log\log n$.


Finally, our results imply the following quantum advantage result, which may or may not be useful.

\begin{corollary}
For all (classical or quantum) classes of sampling problems $\SampC$ for which there exists $\eps < 1$, an $r$-qubit algebraic gate set $\G_1$, and $d : \NN \rightarrow \NN$ such that $\SampC \subseteq \SampQNC^d_{\eps}(\G_1)$ and $dr^d = o(\log n)$, there exists an algebraic and non-universal gate set $\G_2$ such that $\SampQNC^{O(1)}_{0}(\G_2) \not\subseteq \SampC$.
\end{corollary}

Incidentally, given the explicit dependence on the arity $r$ in \thmref{thm:main1} and its corollaries, it is not at all clear how or even if our results can generalize to gate sets with unbounded fan-in. We hope our work inspires more research in this and other directions.

\subsection*{Acknowledgements}

The authors thank Huck Bennett, Emma Dhimitri, David Gosset, Manny Knill, and Daniel Tobias for discussions related to this work. The authors are especially grateful to Mert Okyay for asking if an earlier version of this manuscript on the gate set dependence of shallow quantum circuits generalizes to $\log \log n$-depth quantum circuits. Mert, it does.

\subsection*{AI Usage Disclosure}

An LLM helped develop the main result of this paper. Specifically, the authors asked GPT-5.5 Pro the following question: ``Shallow quantum circuits (i.e., uniform and polynomial size quantum circuit families with depth $d = O(1)$) are outside the reach of the Solovay--Kitaev theorem, so it is not obvious that shallow quantum circuits over one gate set can simulate shallow quantum circuits over a different gate set. I mean this in the sense of sampling from the output distributions of the two circuits. It seems to me that if one gate set is defined over, say, the algebraic numbers, but another is over the transcendental numbers, then there would be no way to get a good enough approximation in the statistical output. Perhaps you don't even have to go to transcendental numbers for this, and that different algebraic number fields is enough. In any case, what are some ideas that might be useful in trying to prove the assertion that quantum shallow circuits are gate set dependent?''. In response, the LLM suggested that measures of arithmetic complexity and their bounds (e.g., the Mahler measure, logarithmic height, and Liouville-type inequalities; see Section~\ref{sec:algebraicnumbertheory}) imply that the single-qubit marginal distributions in shallow quantum circuits over gate sets whose elements are drawn from different finite extensions of $\QQ$ cannot coincide. In the same response, the LLM also suggested that this marginal distribution separation could yield a sizable separation in total variation distance by combining the standard lightcone argument \lemref{lem:independenceargument} with what we later identified as a simple generalization of the Direct Product Lemma of Sahai and Vadhan (\lemref{lem:TVDlemma}). The authors subsequently developed and verified these mathematical arguments, including the generalization to $\log\log n$-depth circuits, without further assistance from AI. No AI was used in the writing of this manuscript, and the authors take full responsibility for its contents and their correctness.

\bibliographystyle{alpha}
\bibliography{references}

\newcommand{\etalchar}[1]{$^{#1}$}
\begin{thebibliography}{GKM{\etalchar{+}}26}

\bibitem[AA11]{AA11}
Scott Aaronson and Alex Arkhipov.
\newblock The computational complexity of linear optics.
\newblock In {\em Proceedings of the Forty-Third Annual ACM Symposium on Theory
  of Computing}, STOC '11, pages 333--342, New York, NY, USA, 2011. Association
  for Computing Machinery.

\bibitem[Aha03]{Aha03}
D.~Aharonov.
\newblock A simple proof that {Toffoli} and {Hadamard} are quantum universal.
\newblock {\em quant-ph/0301040}, 2003.

\bibitem[BG21]{BG21}
Adam Bouland and Tudor G{iurgic{\u a}-Tiron}.
\newblock Efficient universal quantum compilation: An inverse-free
  {S}olovay-{K}itaev algorithm.
\newblock {\em arXiv:2112.02040}, 2021.

\bibitem[BGK18]{BGK18}
Sergey Bravyi, David Gosset, and Robert König.
\newblock Quantum advantage with shallow circuits.
\newblock {\em Science}, 362(6412):308--311, 2018.

\bibitem[BGKT20]{BGKT20}
S.~Bravyi, D.~Gosset, R.~K{\"o}nig, and M.~Tomamichel.
\newblock Quantum advantage with noisy shallow circuits.
\newblock {\em Nat. Phys.}, 16:1040--1045, 2020.

\bibitem[BHR24]{BHR24}
F.~Bencs, J.~Huijben, and G.~Regts.
\newblock Approximating the chromatic polynomial is as hard as computing it
  exactly.
\newblock {\em Comput. Complex.}, 33:1, 2024.

\bibitem[BM26]{BM26}
Y.~Bilu and D.~Marques.
\newblock Values of algebraic functions at {L}iouville numbers.
\newblock {\em Bull. Braz. Math. Soc.}, 57:29, 2026.

\bibitem[BWP26]{BWP23}
A.~Bene~Watts and N.~Parham.
\newblock Unconditional {Q}uantum {A}dvantage for {S}ampling with {S}hallow
  {C}ircuits.
\newblock {\em {Quantum}}, 10:2188, August 2026.

\bibitem[Die17]{Die17}
Reinhard Diestel.
\newblock {\em Graph Theory}, volume 173 of {\em Graduate Texts in
  Mathematics}.
\newblock Springer, Berlin, Heidelberg, 5 edition, 2017.

\bibitem[FGHZ05]{FGHZ05}
Stephen Fenner, Frederic Green, Steven Homer, and Yong Zhang.
\newblock Bounds on the power of constant-depth quantum circuits.
\newblock In {\em Fundamentals of Computation Theory}, volume 3623 of {\em
  Lecture Notes in Computer Science}, pages 44--55. Springer, 2005.

\bibitem[GKM{\etalchar{+}}26]{GKMOW26}
D.~Grier, D.~M. Kane, J.~Morris, A.~Ostuni, and K.~Wu.
\newblock {Quantum Advantage from Sampling Shallow Circuits: Beyond Hardness of
  Marginals}.
\newblock In Shubhangi Saraf, editor, {\em 17th Innovations in Theoretical
  Computer Science Conference (ITCS 2026)}, volume 362 of {\em Leibniz
  International Proceedings in Informatics (LIPIcs)}, pages 73:1--73:14,
  Dagstuhl, Germany, 2026. Schloss Dagstuhl -- Leibniz-Zentrum f{\"u}r
  Informatik.

\bibitem[HRC02]{HRC02}
A.W. Harrow, B.~Recht, and I.L. Chuang.
\newblock Efficient discrete approximation of quantum gates.
\newblock {\em J. Math. Phys.}, 43:4445--4451, 2002.

\bibitem[KSV02]{KSV02}
Alexei~Yu. Kitaev, Alexander~H. Shen, and Mikhail~N. Vyalyi.
\newblock {\em Classical and Quantum Computation}, volume~47 of {\em Graduate
  Studies in Mathematics}.
\newblock American Mathematical Society, Providence, Rhode Island, 2002.

\bibitem[LG19]{LeG19}
Fran{\c{c}}ois Le~Gall.
\newblock Average-case quantum advantage with shallow circuits.
\newblock In {\em 34th Computational Complexity Conference (CCC 2019)}, volume
  137 of {\em Leibniz International Proceedings in Informatics}, pages
  21:1--21:20. Schloss Dagstuhl -- Leibniz-Zentrum f{\"u}r Informatik, 2019.

\bibitem[Mil22]{Mil22}
J.~S. Milne.
\newblock {\em Fields and Galois Theory}.
\newblock Kea Books, Ann Arbor, MI, 2022.

\bibitem[NC11]{NC11}
{Michael A.} Nielsen and {Isaac L.} Chuang.
\newblock {\em Quantum Computation and Quantum Information}.
\newblock Cambridge University Press, anniversary edition, 2011.

\bibitem[Par22]{Par22}
Natalie Parham.
\newblock On the power and limitations of shallow quantum circuits.
\newblock Master's thesis, University of Waterloo, 2022.

\bibitem[Pre18]{Pre18}
John Preskill.
\newblock Quantum {C}omputing in the {NISQ} era and beyond.
\newblock {\em {Quantum}}, 2:79, August 2018.

\bibitem[Shi03]{Shi03}
Yaoyun Shi.
\newblock Both toffoli and controlled-not need little help to do universal
  quantum computing.
\newblock {\em Quantum Info. Comput.}, 3(1):84–92, January 2003.

\bibitem[SV03]{SV03}
Amit Sahai and Salil Vadhan.
\newblock A complete problem for statistical zero knowledge.
\newblock {\em J. ACM}, 50(2):196–249, March 2003.

\bibitem[TD04]{TD04}
Barbara~M. Terhal and David~P. DiVincenzo.
\newblock Adaptive quantum computation, constant depth quantum circuits and
  arthur-merlin games.
\newblock {\em Quantum Information and Computation}, 4(2):134--145, 2004.

\bibitem[Vas26]{Vas26}
Francisca Vasconcelos.
\newblock Depth-optimal quantum compilation, 2026.

\bibitem[Vol99]{Vol99}
Heribert Vollmer.
\newblock {\em Introduction to Circuit Complexity: A Uniform Approach}.
\newblock Texts in Theoretical Computer Science. An EATCS Series. Springer,
  Berlin, Heidelberg, 1999.

\bibitem[Wal00]{Wal00}
Michel Waldschmidt.
\newblock {\em Diophantine Approximation on Linear Algebraic Groups:
  Transcendence Properties of the Exponential Function in Several Variables},
  volume 326 of {\em Grundlehren der mathematischen Wissenschaften}.
\newblock Springer, Berlin, Heidelberg, 2000.

\bibitem[WKST19]{WKST19}
Adam~Bene Watts, Robin Kothari, Luke Schaeffer, and Avishay Tal.
\newblock Exponential separation between shallow quantum circuits and unbounded
  fan-in shallow classical circuits.
\newblock In {\em Proceedings of the 51st Annual ACM SIGACT Symposium on Theory
  of Computing}, pages 515--526. ACM, 2019.

\end{thebibliography}

\end{document}